\documentclass[conference, letterpaper]{IEEEtran}
\IEEEoverridecommandlockouts

\usepackage[
    letterpaper,
    left=0.625in, 
    right=0.625in, 
    top=0.75in, 
    bottom=1.0in, 
    columnsep=0.25in
]{geometry}
\usepackage[hidelinks]{hyperref}
\usepackage{cite}
\usepackage{amsmath,amssymb,amsfonts}
\usepackage{algorithm}
\usepackage{lettrine}
\usepackage{algorithmic}
\usepackage{graphicx}
\usepackage{textcomp}
\usepackage{xcolor}
\usepackage{booktabs}
\usepackage{float}
\usepackage{flushend}

\def\BibTeX{{\rm B\kern-.05em{\sc i\kern-.025em b}\kern-.08em
    T\kern-.1667em\lower.7ex\hbox{E}\kern-.125emX}}

\begin{document}

\title{Integrating Public Key Cryptography into IEEE C37.118 for Secure Synchrophasors


\thanks{This material is based upon work supported by the U.S. Department of Energy, Office of Cybersecurity, Energy Security, and Emergency Response (CESER), under Award Number DE-CR0000050.}
}
\author{
    \IEEEauthorblockN{
        Swodesh Sharma\IEEEauthorrefmark{1},
        Muhammad Asfand Hafeez\IEEEauthorrefmark{3},
        Kazi Hassan Shakib\IEEEauthorrefmark{2},
        Sumit Paudyal\IEEEauthorrefmark{1}, and
        Arslan Munir\IEEEauthorrefmark{3}
    }
    \IEEEauthorblockA{\IEEEauthorrefmark{1}\textit{Florida International University}, Miami, FL, USA}
    \IEEEauthorblockA{\IEEEauthorrefmark{2}\textit{Kansas State University}, Manhattan, KS, USA}
    \IEEEauthorblockA{\IEEEauthorrefmark{3}\textit{Florida Atlantic University}, Boca Raton, FL, USA}
    \IEEEauthorblockA{
    \{sshar152, spaudyal\}@fiu.edu,
    kshakib@ksu.edu,
    \{mhafeez2024, arslanm\}@fau.edu
}
}
\maketitle

\begin{abstract}
Phasor Measurement Units (PMUs) are central to wide-area monitoring, yet the IEEE C37.118 protocol used to transmit their data provides no built-in encryption or authentication, exposing critical synchrophasor streams to eavesdropping, spoofing, and man-in-the-middle attacks. Elliptic Curve Diffie--Hellman Ephemeral (ECDHE) offers strong security with small key sizes, making it well-suited to resource-constrained edge devices. This paper integrates public key cryptography (PKC) into the C37.118 session-establishment phase, confining costly asymmetric operations to a one-time handshake and using symmetric encryption for the high-rate data stream. The approach is validated on a Hardware-in-the-Loop (HIL) testbed in which commercial and virtual PMUs measure the IEEE 39-bus system on a real-time simulator, and an edge device between the PMUs and Phasor Data Concentrator (PDC) performs the key exchange and encryption. The ECDHE setup adds negligible startup overhead, and per-frame cryptographic latency stays well within the 16.7~ms inter-frame budget of the 60~Hz reporting rate, so encrypted frames still transmit at 60~Hz while an application-layer wrapper is designed to preserve IEEE C37.118.2 compliance downstream, validated against our PDC implementation (multi-vendor interoperability untested). These results show that lightweight PKC can secure PMU data streams.
\end{abstract}

\begin{IEEEkeywords}
Hardware-in-the-Loop (HIL), Synchrophasors, PMU, ECDH Ephemeral Encryption, Cybersecurity, Smart Grid, Cyber-Physical Systems, Public Key Cryptography, Authenticated Key Exchange, Perfect Forward Secrecy, AES-GCM, IEEE C37.118.
\end{IEEEkeywords}

\section{Introduction}

Phasor Measurement Units (PMUs)  provide high resolution voltage and current phasors, beyond conventional Supervisory Control and Data Acquisition (SCADA)-based measurements, giving real-time conditions of the power grids~\cite{10153770}, which are at the core of the Wide Area Monitoring System (WAMS). 
PMU data improves grid resilience and reliability, enabling early detection of electromechanical oscillations and unusual grid dynamics so operators can act before a disturbance escalates. Another importance of synchrophasor beyond monitoring is in control applications such as system frequency response, where cyber physical system uses synchrophasor to actively control the grid. This requires robust real-time simulation environments as the control strategies need to be validated before they are actually used in the field \cite{10252446}. The need for high speed data transmission for critical control loops requires a communication protocol that has low latency and maintains data integrity. To standardize its transmission, the IEEE C37.118.2 standard is utilized in the industry. It defines the method for synchrophasor transmission encompassing the measurement type, data format, and message structure \cite{6111222}. Designed for low latency and bandwidth efficiency, IEEE C37.118 omits a cybersecurity layer. A comparison of synchrophasor communication frameworks shows a critical gap. IEC 61850-90-5 includes built-in security mechanisms (Group Domain of Interpretation (GDOI)-based key management, Advanced Encryption Standard (AES)-based encryption, Cryptographic key-based signatures for data integrity), whereas IEEE C37.118 lacks native encryption and authentication features \cite{7741343}. The synchrophasor data transmitted following the C37.118 standard over Transmission Control Protocol/User Datagram Protocol (TCP/UDP) networks is often sent in cleartext. This makes it easier for an attacker to intercept, spoof and do man-in-the-middle (MITM) attacks. Because C37.118 is the most widely used protocol and the absence of intrinsic security measures exposes the power grid to a wide spectrum of cyberattacks. Recent studies show that power systems are increasingly exposed to attacks on the integrity, availability, and confidentiality of measurement data\cite{10418207, 10378661, 10207022, 10839165, 10634523}. Much of this exposure originates at the device level, where assessments of commercial PMUs reveal insecure network configurations that open multiple entry points into the broader WAMS network\cite{10535186}.  
Researchers have proposed several countermeasures, falling broadly into encryption-based prevention, anomaly-based detection~\cite{10352032}, and network-level resilience such as Multipath TCP rerouting and cyber-aware wide-area protection that keep traffic flowing under active compromise~\cite{8707542, 10458870}, though these often demand computational power and infrastructure upgrades infeasible for legacy edge devices under the strict C37.118 timing budget (typically under 20~ms for 60~Hz systems).

Motivated by these constraints, this paper presents a lightweight security extension for IEEE C37.118 that embeds public key cryptography (PKC) within the session-establishment phase while respecting the protocol's strict timing budget. The contribution is threefold. First, a PKC-integrated C37.118 handshake was designed, built on Elliptic Curve Diffie–Hellman Ephemeral (ECDHE) with the elliptic Curve Digital Signature Algorithm (ECDSA) that delivers mutual authentication and perfect forward secrecy (PFS) without altering the underlying data-transport mechanism. Second, a hybrid architecture is adopted that confines the expensive asymmetric operations to a single handshake and then relies on efficient symmetric AES-Galois/Counter Mode (GCM) encryption, keeping the recurring cost low on resource-constrained edge hardware. Third, a comprehensive experimental evaluation is conducted on a Hardware-in-the-Loop (HIL) testbed---comprising a real-time simulator, a commercial hardware PMU, a software PMU, and an edge device proxy, including active man-in-the-middle attack experiments against the deployed link. The scope of this work is the confidentiality, integrity, and mutual authentication of the PMU-to-PDC link.

\section{Proposed Real-time Encryption Testbed}
The proposed methodology is organized into two primary stages. First is the design and configuration of the HIL testbed, and second is the integration of the ECDH-based authentication and key establishment module for securing the synchrophasor data streams. 

\subsection{HIL Testbed Design}
\begin{figure}[H]
    \centering
    \includegraphics[width=0.95\linewidth]{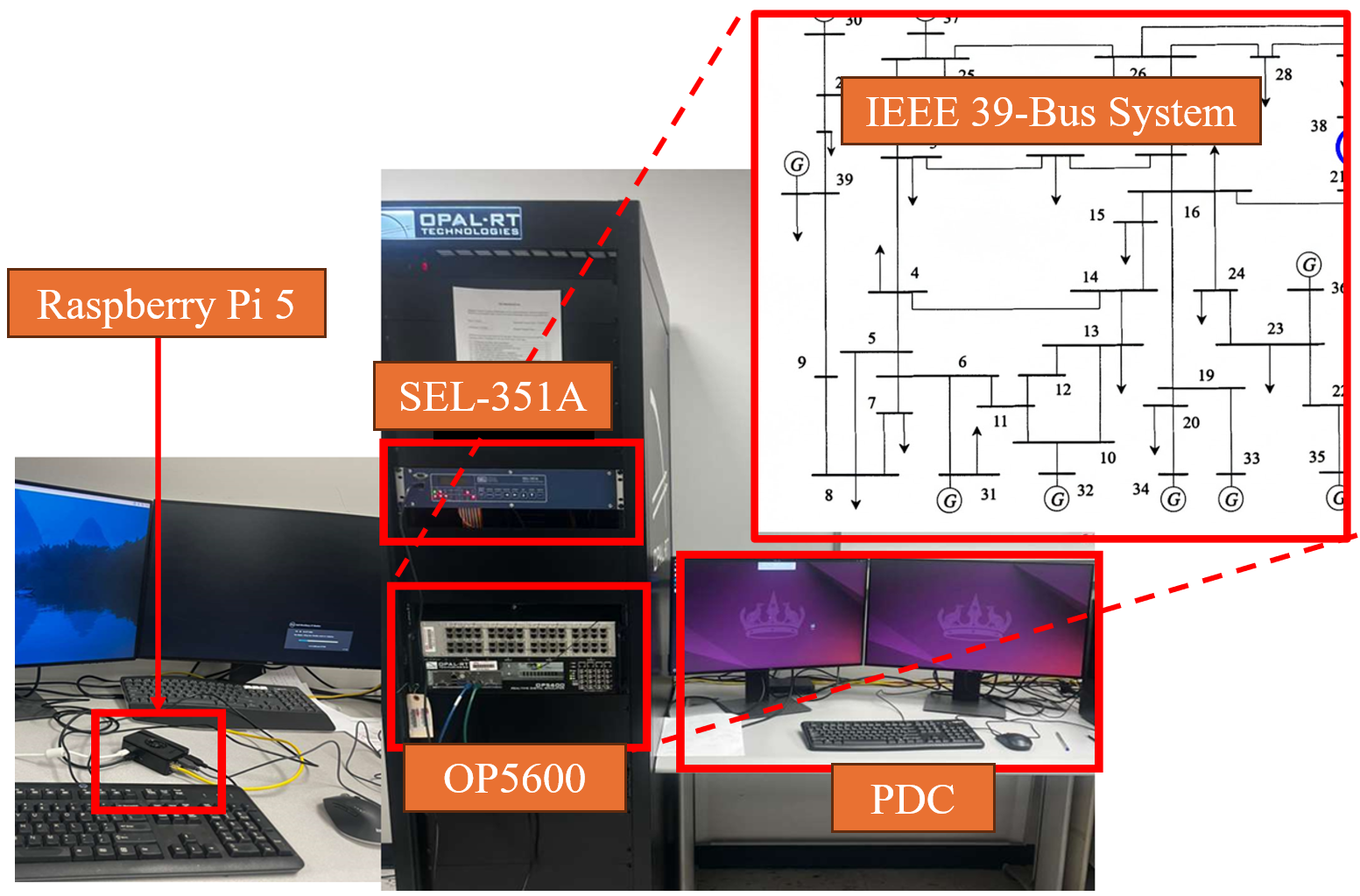}
    \caption{HIL Testbed with IEEE 39-Bus System running in Real-Time.}
    \label{fig:Testbed_CaseStudy}
\end{figure}

The HIL testbed consists of a real-time power system simulator, physical PMUs, and a communication network that mimics a real-world utility network. This testbed allows the encrypted communication link to be tested without impacting a live power system. The overall diagram of this integrated testbed is shown in Fig. \ref{fig:Testbed_CaseStudy}. Two types of PMUs are used to measure the current and voltage of the bus. One is the physical commercial PMU device, which is compliant with the IEEE C37.118.2 standard, and the other is a software-based PMU implemented in a real-time simulator. Both PMUs are configured to sample data at 60 samples per second, providing high-resolution measurements for analysis.

\subsection{Experimental Setup}
To simulate real-time conditions, the IEEE 39-bus system (10 generators, 12 transformers, 46 lines) \cite{IEEE39}, is modeled within the Artemis Library of eMegaSim in OPAL-RT (OP5600). The simulation operates with a fixed time step of 50 $\mu$s, ensuring a high-fidelity representation of dynamic power system behavior.

\subsubsection{Virtual PMU Implementation}

\begin{figure}[H]
    \centering
    \includegraphics[width=0.95\linewidth]{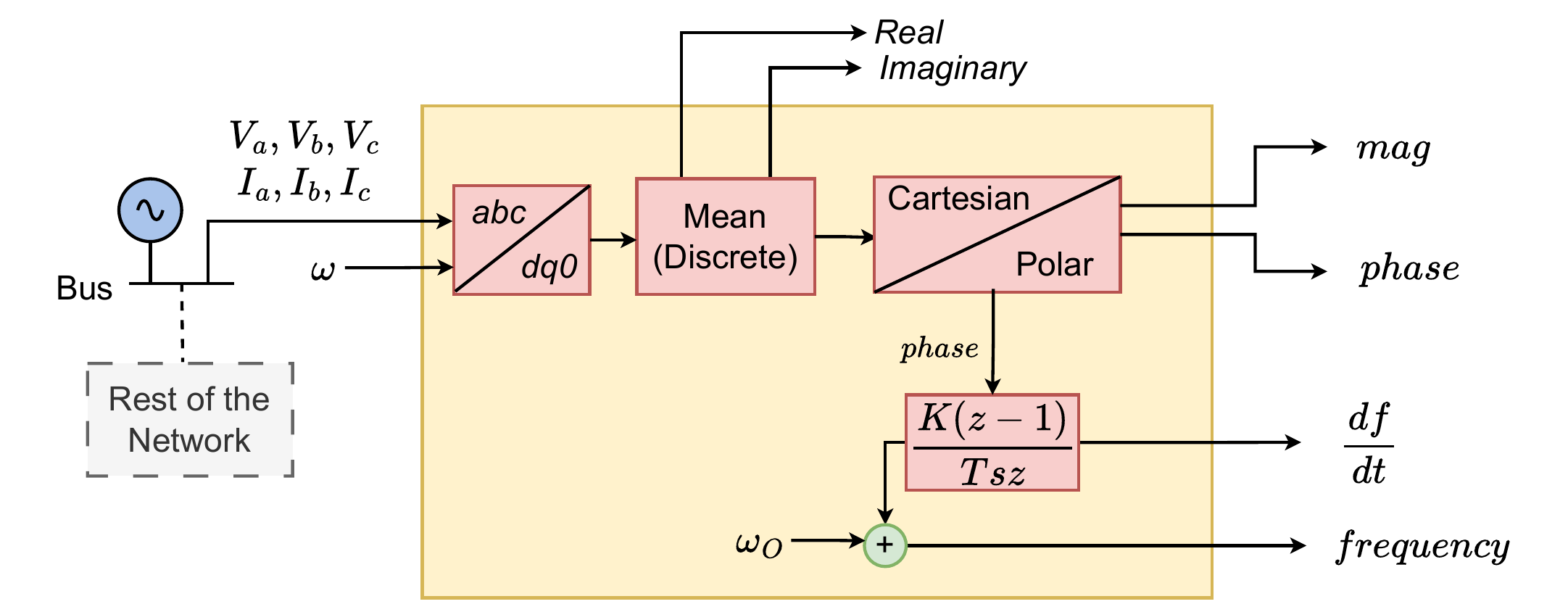}
    \caption{Positive-sequence phasor calculation for frequency and ROCOF in the Simulink virtual PMU.}
    \label{fig:positive_sequence_frequency_rocof}
\end{figure}

The software-based PMU is implemented in MATLAB/Simulink, and it uses the discrete Fourier transform (DFT) algorithm to compute the phasors from the voltage and current waveforms. To measure the system frequency and rate of change of frequency (ROCOF), positive sequence components are calculated from the instantaneous $3\phi$ voltage signals which are then used to compute the system frequency and ROCOF. This is illustrated in Fig.~\ref{fig:positive_sequence_frequency_rocof}. The PMU model includes functionalities for timestamping, data formatting, and communication protocols to ensure compatibility with standard PMU data streams. The computed phasors, frequency, and ROCOF are then packaged into a data frame according to the IEEE C37.118.2 standard for PMU data transmission. This data frame is then sent over a TCP/IP socket to the receiving end for encryption.

\subsubsection{Commercial SEL-351A PMU Implementation}
\begin{figure}[H]
    \centering
    \includegraphics[width=0.95\linewidth]{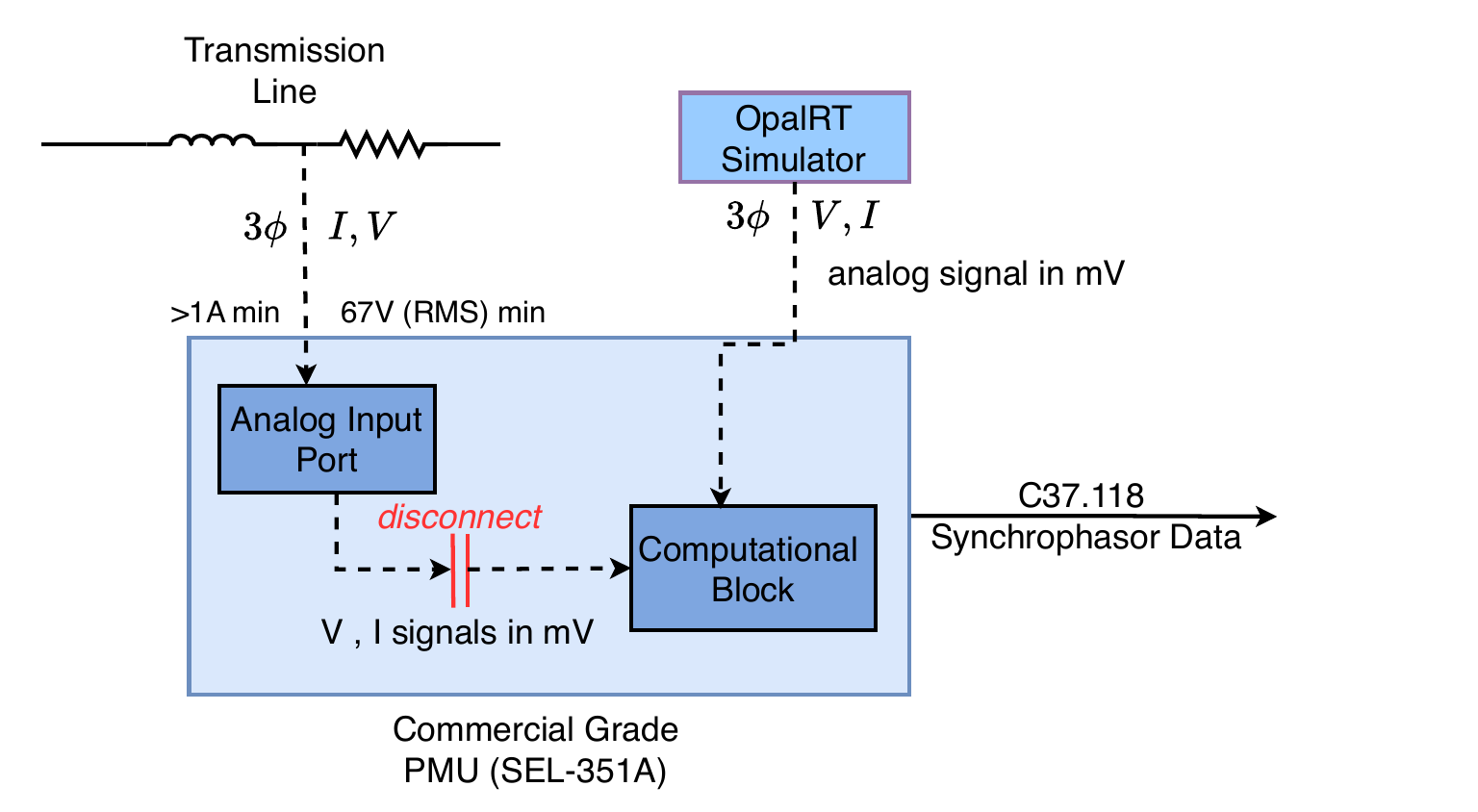}
    \caption{SEL-351A modification using the test port.}
    \label{fig:sel_351a_test_port}
\end{figure}

The commercial SEL-351A PMU is modified for laboratory use to accommodate the OPAL-RT’s ±16 V outputs, which cannot directly drive the relay's standard 120 V / 4 A inputs. To eliminate the need for a power amplifier, scaled analog signals representing the $3\phi$ voltages and currents are injected directly into the relay's test port, as illustrated in Fig.~\ref{fig:sel_351a_test_port}.

\subsection{Baseline PMU Data Retrieval Protocol}
During the synchrophasor retrieval process, a bidirectional client-server handshake is employed. The Phasor Data Concentrator (PDC) sends a command to the PMU through Raspberry Pi 5. First, there is the transmission of configuration frames, followed by streaming, and then termination. The PMU receives the \texttt{Send Configurations} command, and it replies with a config frame. This config frame contains the metadata that is needed to parse the binary streams. After the PDC receives the configuration frame, the PDC sends a command to start data transmission, after which the PMU continuously sends the time-stamped synchrophasor data. The session concludes when the PDC sends the \texttt{Stop Data Transmission} command.

\subsection{ECDH-Based Security Integration}
\begin{figure*}[!ht]
    \centering
    \includegraphics[width=0.95\linewidth]{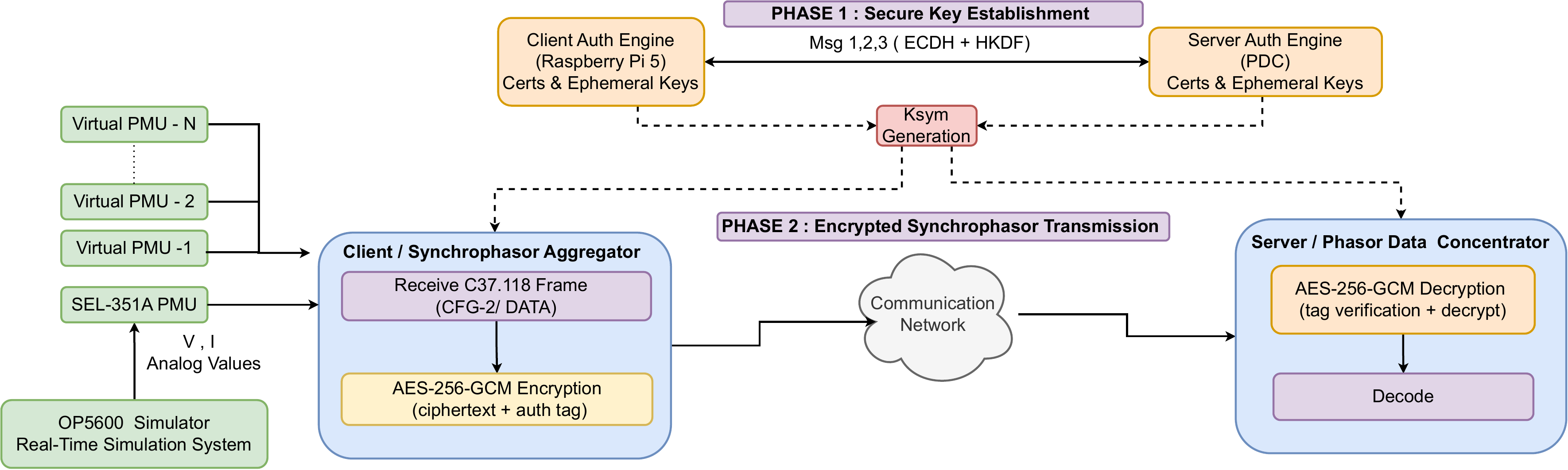}
    \caption{High-level architecture of the proposed secure synchrophasor framework.}
    \label{fig:overall_framework}
\end{figure*}

Algorithm \ref{alg:ecdh_handshake} presents the proposed key establishment protocol, which constitutes an improved version of the scheme in  \cite{hafeez2025secure} by addressing its lack of Perfect Forward Secrecy (PFS). The protocol implements an authenticated four-message ECDHE key exchange over NIST P256, with ECDSA-P-256 signatures binding ephemeral keys to long-term identities. To mitigate MITM attacks, the client and server perform an authenticated exchange of ephemeral public keys. Each entity signs its respective ephemeral public key using its long-term ECDSA signing key (\(k_{pr,SIG,S}\) for the server and \(k_{pr,SIG,C}\) for the client). The resulting signed ephemeral public keys are then transmitted as \(\alpha_{TS}\) and \(\alpha_{TC}\), respectively. Following successful signature verification, each entity independently derives a shared ECDH secret, which is then processed by a Hash-based Key Derivation Function (HKDF) to obtain a temporary local key ($K_{local}$). The key $K_{local}$ is subsequently used to provide confidentiality and integrity for all sensitive handshake payloads, including the client certificate, a freshness nonce ($r_i$), and a server-generated 256-bit AES session key ($K_{sym}$). Nonce-based binding across protocol messages prevents replay attacks, while Hash-based Message Authentication Code (HMAC) tags computed over each ciphertext ensure message integrity and authenticity. After decryption, $K_{sym}$ is used as the symmetric key to encrypt high-throughput IEEE C37.118 PMU data frames for a server-specified validity interval $T$, thus achieving forward secrecy and allowing centralized key management. Fig.~\ref{fig:overall_framework} illustrates the overall framework.

Once the time interval $T$ elapses, the client initiates an in-band ephemeral rekeying process to derive a fresh $K_{sym}$ without interrupting the TCP connection. Both parties generate new ephemeral EC key pairs, exchange public keys authenticated using HMAC under $K_{local}$ from the \emph{expiring} session, and perform a new ECDH exchange followed by HKDF-SHA256 derivation; the rekey handshake includes a monotonic epoch counter bound into the HMAC, so a compromised $K_{sym}$ cannot be replayed to hijack a later rekey once the epoch advances. The client utilizes a multithreaded design: while the main thread negotiates and generates the new $K_{sym}$, a dedicated reader thread simultaneously buffers incoming C37.118 PMU frames into a thread-safe queue, ensuring zero frame loss during the transition. Two authenticated symmetric backends were tested for the data transfer phase: AES-256 Cipher Block Chaining (CBC) with a random 128-bit IV per frame (prepended to the ciphertext, never reused) followed by an HMAC-SHA-256 tag over IV$\|$ciphertext; and AES-256-GCM, using a monotonic 96-bit (12-byte counter) nonce per frame for single-pass confidentiality and integrity. 

\begin{algorithm}[t]
\footnotesize
\caption{Authenticated Ephemeral ECDH with Session Key}
\label{alg:ecdh_handshake}
\begin{algorithmic}[1]
\STATE \textbf{Input:} Long-term certificates and signing keys of Server ($S$) and Client ($C_i$)
\STATE \textbf{Output:} Shared symmetric session key $K_{\text{sym}}$ valid for lifetime $T$

\STATE \textbf{Phase 1: Server Hello}
\STATE $S$ generates ephemeral keypair $(k_{pr,S},\, k_{pub,S})$ and session key $K_{\text{sym}}$ with lifetime $T$
\STATE $S$ signs its ephemeral public key: \\$\alpha_{TS} \leftarrow \text{ECDSA}_{k_{pr,SIG,S}}(k_{pub,S})$
\STATE $S \to C_i$: $\text{Cert}_S \parallel k_{pub,S} \parallel \alpha_{TS}$
\STATE \textbf{Phase 2: Client Response}
\STATE $C_i$ verifies $\text{Cert}_S$ against trusted CA
\STATE $C_i$ verifies transcript signature: \\$\alpha_{TS} \stackrel{?}{=} \text{ECDSA}_{k_{pub,SIG,S}}(k_{pub,S})$
\STATE $C_i$ generates ephemeral keypair $(k_{pr,C_i},\, k_{pub,C_i})$ and nonce $r_i$
\STATE $C_i$ signs its ephemeral public key: \\$\alpha_{TC} \leftarrow \text{ECDSA}_{k_{pr,SIG,C_i}}(k_{pub,C_i})$
\STATE $C_i$ derives: $K_{\text{local}} \leftarrow \text{HKDF}\bigl(\text{ECDHE}(k_{pr,C_i},\, k_{pub,S})\bigr)$
\STATE $C_i$ encrypts certificate and nonce: $m^r_{C_i} \leftarrow \text{Enc}_{K_{\text{local}}}(\text{Cert}_{C_i},\, r_i)$
\STATE $C_i$ computes integrity tag: $h_m \leftarrow \text{HMAC}_{K_{\text{local}}}(m^r_{C_i})$
\STATE $C_i \to S$: $m^r_{C_i} \parallel h_m \parallel k_{pub,C_i} \parallel \alpha_{TC}$

\STATE \textbf{Phase 3: Server Authentication and Key Delivery}
\STATE $S$ derives: $K_{\text{local}} \leftarrow \text{HKDF}\bigl(\text{ECDHE}(k_{pr,S},\, k_{pub,C_i})\bigr)$
\STATE $S$ verifies: $h_m \stackrel{?}{=} \text{HMAC}_{K_{\text{local}}}(m^r_{C_i})$
\STATE $S$ decrypts: $(\text{Cert}_{C_i},\, r_i) \leftarrow \text{Dec}_{K_{\text{local}}}(m^r_{C_i})$
\STATE $S$ verifies $\text{Cert}_{C_i}$ against trusted CA
\STATE $S$ verifies transcript signature: \\$\alpha_{TC} \stackrel{?}{=} \text{ECDSA}_{k_{pub,SIG,C_i}}(k_{pub,C_i})$
\STATE $S$ encrypts session material: $y_{C_i} \leftarrow \text{Enc}_{K_{\text{local}}}(K_{\text{sym}},\, r_i,\, T,\, ID_S)$
\STATE $S$ computes integrity tag: $h_y \leftarrow \text{HMAC}_{K_{\text{local}}}(y_{C_i})$
\STATE $S \to C_i$: $y_{C_i} \parallel h_y$
\STATE \textbf{Phase 4: Client Key Acceptance}
\STATE $C_i$ verifies: $h_y \stackrel{?}{=} \text{HMAC}_{K_{\text{local}}}(y_{C_i})$
\STATE $C_i$ decrypts: $(K_{\text{sym}},\, r'_i,\, T,\, ID_S) \leftarrow \text{Dec}_{K_{\text{local}}}(y_{C_i})$
\STATE $C_i$ verifies nonce binding: $r'_i \stackrel{?}{=} r_i$
\STATE $C_i$ verifies $ID_S$ and stores $K_{\text{sym}}$
\STATE \textbf{Result:} $K_{\text{sym}}$ is established for PMU frame encryption for lifetime $T$
\end{algorithmic}
\end{algorithm}

\section{Results and Discussion}
This section presents the experimental results from the HIL testbed, covering the handshake timing, PMU configuration overhead, per-frame cryptographic latency, data size expansion, and energy consumption analysis.
 
\subsection{Initial Handshake and Ephemeral Key Generation}
The initial handshake establishes the secure channel between the Raspberry Pi (Client) and the Server. Table~\ref{tab:handshake} presents the synchronized timing log for this phase. Across five runs the handshake completes in $67.58 \pm 1.84$~ms (best 66.71~ms , worst 70.87~ms). The handshake is identical for both symmetric backends, since the choice of data-phase cipher does not affect key establishment.

\begin{table}[t]
    \centering
    \caption{Client-Server Handshake Timing Analysis (mean of five runs)}
    \label{tab:handshake}
    \resizebox{1\linewidth}{!}{%
    \begin{tabular}{@{}llcc@{}}
        \toprule
        \textbf{Seq} & \textbf{Operation} & \textbf{Client Time (ms)} & \textbf{Server Time (ms)} \\
        \midrule
        1  & Certificate/Key Loading              & 4.211 & --    \\
        2  & Server Certificate Verification      & 3.747 & --    \\
        3  & $\alpha_{TS}$ Signature Verification  & 1.245 & --    \\
        4  & Client Ephemeral Key Generation      & 1.411 & --    \\
        5  & $\alpha_{TC}$ Signature Generation    & 1.321 & --    \\
        6  & ECDH Key Exchange                    & 0.882 & --    \\
        7  & HKDF Key Derivation ($k_{local}$)     & 0.147 & --    \\
        8  & Encrypt $m_{rCi}$                      & 0.054 & --    \\
        9  & HMAC Generation ($hm$)                 & 0.011 & --    \\
        10 & Verify HMAC ($hm$)                     & --    & 0.004 \\
        11 & Client Verification                  & --    & 1.048 \\
        12 & Verify HMAC ($hy$)                     & 0.028 & --    \\
        13 & Decrypt $yCi$ \& Extract $k_{sym}$     & 0.017 & --    \\
        \midrule
        \multicolumn{2}{@{}l}{\textbf{End-to-end Handshake (wall clock)}} & \multicolumn{2}{c}{$\boldsymbol{67.58 \pm 1.84}$} \\
        \bottomrule
    \end{tabular}%
    }
\vspace{-2mm}
\end{table}

\subsection{PMU Configuration and Connection Establishment}
Before cyclic transmission, the Raspberry Pi connects to the PMU via TCP to exchange configuration frames (CFG-2), acquiring the metadata necessary to interpret the incoming phasor data. The configuration phase is executed once per session. The Raspberry Pi quickly establishes the link (2.46 ms) and processes the configuration frame using AES-256-GCM with negligible cryptographic overhead (0.058 ms total for single-pass encryption and authentication). The 514-byte CFG frame is protected in a single pass and leaves as 542 bytes on the wire.

\subsection{PMU Data Transmission, Encryption, and Decryption}
Following the configuration phase, the system enters the cyclic data transmission state. The synchrophasor data is encrypted and authenticated using AES-GCM, and transmitted to the server. Table~\ref{tab:data_cycle} details the timing breakdown for a single representative data frame.
The overall total cryptographic latency overhead caused is 0.046 ms per frame with AES-GCM whereas it is 0.085 ms per frame with AES-CBC + HMAC, confirming that the encryption layer introduces negligible latency compared to network transmission and PMU data reporting rates.

\begin{table}[!htbp] 
\centering
\caption{PMU Data Processing and Transmission Cycle (Average stats over 1{,}000 frames)}
\label{tab:data_cycle}
\resizebox{1\columnwidth}{!}{%
\begin{tabular}{lllc}
\toprule
\textbf{Phase} & \textbf{Operation} & \textbf{Device} & \textbf{Duration (Avg ms)} \\
\midrule
\textbf{Acquisition} & TCP Connection to PMU & Client (Pi) & 2.459 \\
& Receive Data from PMU & Client (Pi) & 16.430 \\
\midrule
\textbf{Processing} & \textit{ AES-GCM} & & \\
& Auth. \& Encryption (1-pass) & Client (Pi) & 0.028 \\
\cmidrule{2-4}
& \textit{ AES-CBC + HMAC} & & \\
& \quad -- Encryption (AES-CBC) & Client (Pi) & 0.018 \\
& \quad -- HMAC Generation & Client (Pi) & 0.007 \\
\midrule
\textbf{Transmission} & Send to Server & Client (Pi) & 0.013 \\
\midrule
\textbf{Validation} & \textit{ AES-GCM} & & \\
& Auth. \& Decryption (1-pass) & Server & 0.018 \\
\cmidrule{2-4}
& \textit{ AES-CBC + HMAC} & & \\
& \quad -- HMAC Verification & Server & 0.040 \\
& \quad -- Decryption (AES-CBC) & Server & 0.020 \\
\cmidrule{2-4}
& C37.118 Decoding & Server & $\sim$0.450 \\
\bottomrule
\end{tabular}%
}
\end{table}

\subsection{Data Size Overhead Analysis}
The implementation of the ECDH encryption protocol introduces data overhead. Using AES-256-GCM avoids traditional block padding and folds integrity verification directly into the cipher. The size of the base plaintext frame is 108 bytes in the baseline setup (without any encryption). AES-256-GCM adds a 12-byte nonce and 16-byte tag (136 B total, +25.9\%); AES-256-CBC+HMAC needs block padding, adding 52 B (+48.1\%), consistent with Fig.~5. Replay protection at the data-plane relies on the C37.118 frame timestamp rather than the cipher (a byte-exact replay still passes the GCM/HMAC tag, Table III); frames outside a $\pm$1-frame (16.7~ms) acceptance window relative to local receiver clock are rejected, assuming Network Time Protocol (NTP)-synchronized PDC/aggregator clocks with sub-frame skew. This overhead of 0.046~ms per frame is negligible relative to the budget. 

\begin{figure}[!hbtp]
    \centering
    \includegraphics[width=0.85\linewidth]{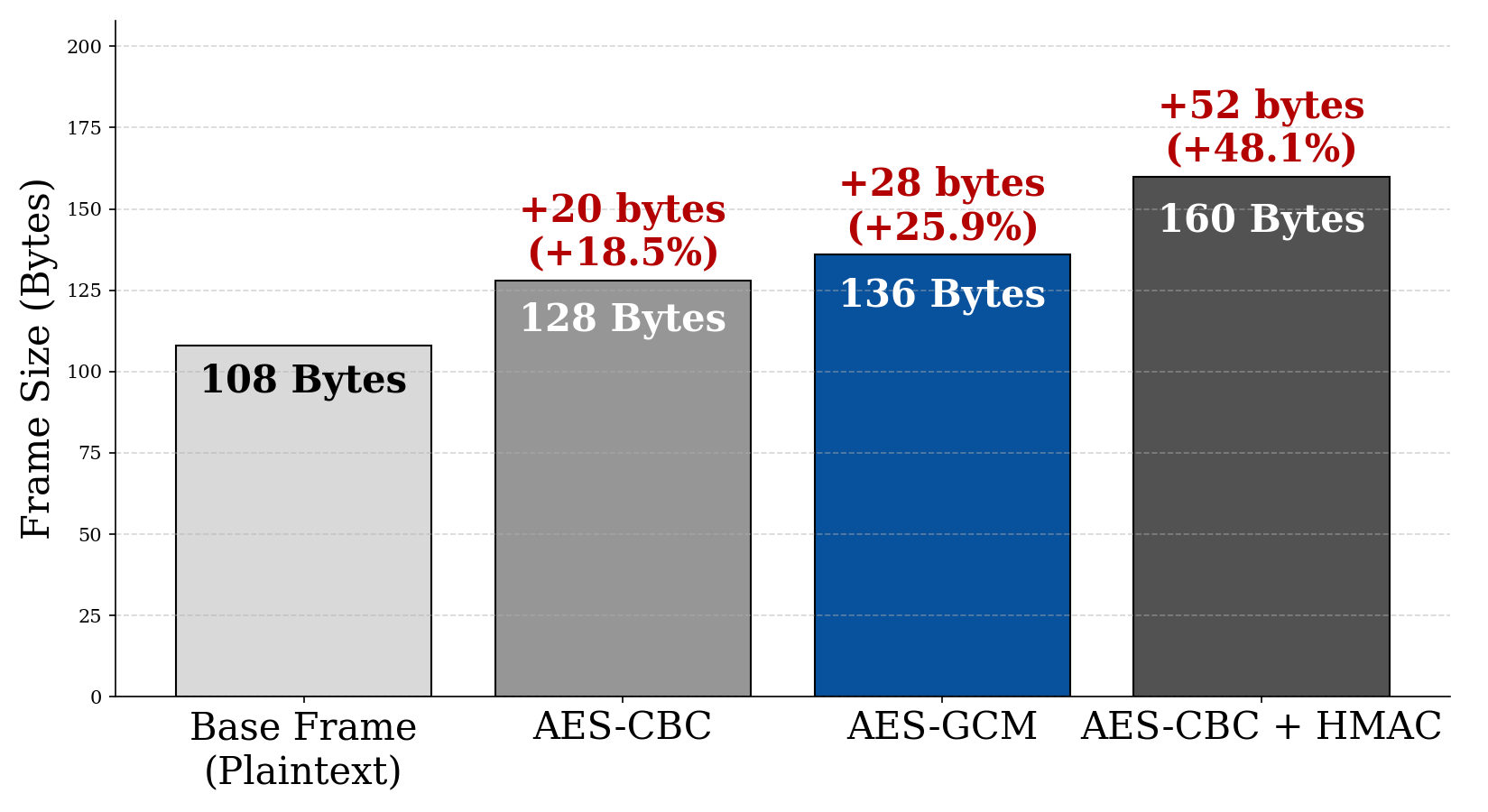}
    \caption{Frame size overhead of AES-CBC, AES-GCM, and AES-CBC+HMAC relative to the plaintext IEEE C37.118 PMU frame.}
    \label{fig:data_overhead}
\vspace{-4mm}
\end{figure}

\subsection{Power Consumption and Energy Analysis}
Power measurements were obtained using the vcgencmd utility, which queries the Raspberry Pi's internal power management subsystem to log total system power consumption during the secure transmission session. During the initial \textit{Handshake and Key Generation Phase} ($t < 70$ ms), power consumption rises to an average peak of nearly 6 Watts, driven by the computationally intensive asymmetric cryptography required to authenticate the device and generate the symmetric session key ($K_{sym}$). Once $K_{sym}$ is established, the system transitions to the \textit{Encrypted PMU Transmission Phase}. In this phase, the payload is secured using AES-GCM where the power consumption drops and stabilizes at approximately 2.2 Watts. Continuous AES-GCM encryption introduces an energy overhead of 1,104 $\mu J/s$. For comparison, utilizing AES-CBC alone requires an overhead of 912 $\mu J/s$, which rises significantly to 2,040 $\mu J/s$ when combined with HMAC.

\subsection{Adversarial Validation}
To test the claims in practice, an active man-in-the-middle proxy was placed between the client and PDC, relaying every handshake and data frame while free to tamper with, drop, or replay any field. Table~\ref{tab:attacks} lists the outcomes. On the handshake, forged server signatures fail client-side ECDSA verification, any edit to the Msg2/Msg3 payloads or tags fails the HMAC or GCM check and closes the connection, and a replayed handshake is caught by the nonce $r_i$. On the data path, bit-flips on the IV, ciphertext, or tag are dropped by the integrity check. A byte-exact frame replay passes the tag but is caught by the C37.118 payload timestamp, which is what motivates the freshness window. Availability attacks such as floods and partial-message stalls are out of scope. Together these confirm the confidentiality, integrity, authentication, and freshness claims.
\vspace{-2mm}
\begin{table}[!ht]
    \centering
    \caption{Adversarial Validation on the HIL Testbed}
    \label{tab:attacks}
    \resizebox{\columnwidth}{!}{%
    \begin{tabular}{@{}lll@{}}
        \toprule
        \textbf{Attack} & \textbf{Defense relied on} & \textbf{Outcome} \\
        \midrule
        Server-signature forgery (MITM) & ECDSA transcript sig. & Rejected (client aborts) \\
        Msg2 tampering ($h_m$, $m^r_{C_i}$) & HMAC over $K_{local}$ & Rejected (server closes) \\
        Msg3 tampering ($y_{C_i}$, $h_y$) & HMAC over $K_{local}$ & Rejected (client aborts) \\
        Handshake replay & Nonce $r_i$ binding & Rejected (nonce mismatch) \\
        Data-frame bit-flip & GCM tag / HMAC & Rejected (frame dropped) \\
        Data-frame replay & C37.118 timestamp & Detected (stale time) \\
        Handshake DoS / flood & --- (out of scope) & Not mitigated \\
        \bottomrule
    \end{tabular}%
    }
\vspace{-2mm}
\end{table}

\section{Conclusion}
In this work, IEEE C37.118 was secured against its lack of native encryption and authentication by adding Public-Key cryptography into its session-establishment phase. An authenticated ephemeral ECDH exchange signed with ECDSA gives the PMU-to-PDC link mutual authentication and perfect forward secrecy. The data stream then rides on symmetric AES-GCM with in-band rekeying. The design was validated on a Hardware-in-the-Loop testbed running the IEEE 39-bus system. Measurements came from a commercial SEL-351A and virtual PMUs fed through a Raspberry Pi 5 proxy. The one-time handshake takes 67.58~ms. Each frame adds only 0.046~ms of crypto and expands by 28 bytes (25.9\%). Steady-state power holds near 2.2~W. Every encrypted frame still clears the 16.7~ms budget of the 60~Hz reporting rate. Baseline comparison against TLS 1.3/DTLS 1.3 and evaluation under lossy or multi-PMU conditions remain open for future work.

\bibliographystyle{IEEEtran}
\bibliography{references}
\end{document}